\documentclass[conference]{IEEEtran}
\IEEEoverridecommandlockouts

\usepackage{cite}
\usepackage{amsmath,amssymb,amsfonts}
\usepackage{amsthm}

\usepackage{algorithm}
\usepackage{algorithmic}

\usepackage{booktabs}
\usepackage{graphicx}
\usepackage{subcaption}
\usepackage{textcomp}
\usepackage{xcolor}
\usepackage{enumitem}
\usepackage{multirow}
\usepackage{url}
\usepackage{hyperref}
\hypersetup{colorlinks=true, linkcolor=blue, citecolor=blue, urlcolor=cyan}
\def\BibTeX{{\rm B\kern-.05em{\sc i\kern-.025em b}\kern-.08em
    T\kern-.1667em\lower.7ex\hbox{E}\kern-.125emX}}

\newif\ifrevmarks \revmarkstrue
\ifdefined\revclean \revmarksfalse \fi 
\ifrevmarks
  
  \newcommand{\revold}[1]{{\color{gray}#1}}
\else
  
  \newcommand{\revold}[1]{}
\fi

\newtheoremstyle{myCustomStyle}{2pt}{2pt}{\normalfont}{0pt}{}{.}{0.5em}{}
\theoremstyle{myCustomStyle}
\newtheorem{myDef}{\textsc{Definition}}

\newtheorem{myEx}{\textsc{Example}}

\begin{document}
\bstctlcite{IEEEexample:BSTcontrol}

\title{TS-HotIndex: Time-Series-Aware Predictive Query Indexing for Blockchain Data Retrieval}

\newcommand{\affline}[1]{\makebox[0.45\textwidth]{\textit{#1}}}
\author{

\IEEEauthorblockN{1\textsuperscript{st} Chenchen Yan}
\IEEEauthorblockA{
\affline{School of Computer Science and Engineering} \\
\textit{Northeastern University}\\
Shenyang, China \\
yanchenchen@stumail.neu.edu.cn}

\and

\IEEEauthorblockN{2\textsuperscript{nd} Junchang Xin\textsuperscript{*}
\thanks{\textsuperscript{*}Corresponding author.}}
\IEEEauthorblockA{
\affline{School of Computer Science and Engineering} \\
\textit{Northeastern University}\\
Shenyang, China \\
xinjunchang@mail.neu.edu.cn}

\and[\hfill\break\hspace*{\fill}]

\IEEEauthorblockN{3\textsuperscript{rd} Yusen Mao}
\IEEEauthorblockA{
\affline{School of Computer Science and Engineering} \\
\textit{Northeastern University}\\
Shenyang, China \\
maoyusen@stumail.neu.edu.cn}

\and

\IEEEauthorblockN{4\textsuperscript{th} Zhiqiong Wang}
\IEEEauthorblockA{
\affline{College of Medicine and Biological Information Engineering} \\
\textit{Northeastern University}\\
Shenyang, China \\
wangzq@bmie.neu.edu.cn}
}

\maketitle

\begin{abstract}
Blockchain systems provide tamper-evident data management, and their historical data are queried repeatedly for verification, analytics, provenance tracking, and compliance auditing. Every such query leaves a trace, so the accesses to each shard constitute a time series. Existing blockchain query schemes optimize the evaluation of a query that has already arrived, whereas storage-oriented schemes place data by static rules or by retrospective access counters. Neither anticipates where the next window of queries will land, so both react slowly to periodic demand, bursty traffic, and hotspot migration. To this end, we propose \textsc{TS-HotIndex}, a time-series-aware predictive query indexing framework for blockchain data retrieval. \textsc{TS-HotIndex} summarizes shard-level access logs into five interpretable temporal factors, predicts next-window shard hotness from them, and materializes that prediction as a two-level index binding each predicted hot shard to its storage location and its verification reference. A query probes the temporal hot bucket first and falls back to a complete shard directory otherwise, so prediction accelerates localization before data reconstruction while Merkle-style commitments keep every accepted answer auditable. Prediction is thus an optimization and never a correctness dependency. Experiments offer evidence that \textsc{TS-HotIndex} lowers query latency by 18.2\% and raises throughput by 22.3\% over a static authenticated index, and lowers latency by 21.1\% under hotspot migration, while shipping a 412-byte proof against the static index's 448 bytes.
\end{abstract}


\section{Introduction}\label{sec:intro}

Blockchains and blockchain databases now serve enterprise data management, financial services, and energy data trading~\cite{androulaki2018hyperledger,dinh2017blockbench,el2019blockchaindb,liu2026clusteredfl}. Beyond its role as a ledger, however, a blockchain is also a workload. Its records are written once and then queried many times, and every query leaves a trace of which part of the ledger it touched. Grouped by shard and ordered by time, these traces constitute access sequences. While the ledger is immutable, the workload over it evolves over time.

Applications drive that workload in recognizable shapes. A compliance auditor re-reads the same reporting range at the close of every period, so a block range that stays cold for weeks turns hot on a schedule. A contract draws sudden attention, and the shards holding its recent transactions absorb a burst of queries within minutes. An analytics dashboard advances a rolling window along the chain, so the hot region migrates from one shard to the next as the window slides. Answering any of these is not a lookup. A large ledger is asked for Boolean range results, graph reachability, semantic keyword matches, top-$k$ transaction paths, and provenance chains~\cite{xu2019vchain,yao2025vgq,yao2023learned,hao2022efficient,yao2023efficient}, and every one of them must return cryptographic evidence together with its result, so processing is a compound pipeline that locates candidate data, collects the relevant shards, fetches the proof objects, and validates the answer against on-chain commitments. However, every stage of that pipeline is planned only once the query has arrived. As the ledger grows and its data are fragmented, replicated, or erasure-coded across many nodes, localization alone costs a directory traversal that the regularity of the workload could have paid for in advance.

We aim to make blockchain retrieval anticipate its workload rather than only react to it. This raises two challenges.

\textit{Challenge 1: How to predict which shards will be hot before the query pressure arrives.} Hotness-aware storage mechanisms rank data by counters such as access frequency, recency, or read/write ratio~\cite{qi2020bftstore,du2023partitionchain,zhang2025dynamicec}. A counter reports what has already happened. It cannot separate a shard whose moderate frequency is rising from one whose equal frequency is decaying; it assigns a low average score to a shard queried heavily but only once per period; and it registers a burst only after it has been served. Collapsing the three cases into one scalar delays every promotion by at least one window. A heavyweight forecaster is no remedy. An online node re-ranks thousands of shards while answering queries, so lightweight representations are preferred where a decision recurs~\cite{yao2024tsec,xu2026tcrl,li2026localizing}, and a structure rebuilt every window oscillates~\cite{li2022evolutionary}.

\textit{Challenge 2: How to turn a prediction into verifiable query localization.} A ranked list of shard identifiers is not an index. It does not say which node holds a shard, at which offset, under which encoding parameters, against which committed root, or which proof object a client must collect before accepting the answer; and a prediction that outlives the placement it assumed is worse than no prediction at all. Authenticated indexes supply that metadata, but they organize it around the predicate of the query in hand rather than around a forecast~\cite{xu2019vchain,wang2022vchainplus,yao2025vgq,hao2022efficient,yao2023learned}. Any structure that promotes shards on a prediction inherits that prediction's errors, so a missed hotspot must cost latency and never correctness. No existing blockchain index carries a forecast and a verification reference in one entry.

To address these two challenges we propose \textsc{TS-HotIndex}. For the first, it derives five interpretable temporal factors from a bounded sliding window of shard-level query logs, and their weighted combination is the predicted next-window hotness. For the second, it materializes that prediction as a proof-aware two-level index: a temporal hot bucket holding the top-ranked predicted shards, and a complete shard directory. A miss falls back to the directory, so prediction is an optimization and not a correctness dependency. The benefit is not universal. A workload whose popularity order never moves is served as well by a fixed ordering; \textsc{TS-HotIndex} targets the workloads whose order does move.

The main contributions are summarized as follows.

\begin{itemize}[leftmargin=*]
\item We formulate predictive blockchain retrieval for temporally dynamic workloads. It asks which shards the next window of queries will touch rather than how to evaluate the query in hand, a question no static authenticated index is posed.

\item We design a lightweight time-series hotness model at shard granularity. It reads intensity, trend, burstiness, seasonality, and verification reliability off the ordinary query log, and it is refreshed once per window rather than once per query.

\item \textbf{we} We propose \textsc{TS-HotIndex}, a proof-aware two-level index that binds each predicted hot shard to its storage location and its verification reference. Fast routing and a safe fallback path therefore coexist, and prediction error is decoupled from query correctness.

\item An experimental study offers evidence that \textsc{TS-HotIndex} lowers query latency by 18.2\% and raises throughput by 22.3\% over a static authenticated index, reaches a 21.1\% latency reduction under hotspot migration, and ships a 412-byte proof against the static index's 448 bytes.
\noindent \textbf{we} We propose
\end{itemize}

\section{Related Work}\label{sec:related}

\noindent\textbf{Blockchain query processing.} vChain and vChain+ answer verifiable Boolean range queries with accumulators and authenticated indexes~\cite{xu2019vchain,wang2022vchainplus}, EtherQL and BlockSci add query and analysis layers over ledger histories~\cite{li2017etherql,kalodner2020blocksci}, and later work extends the line to graph, top-$k$ path, and trajectory queries~\cite{yao2025vgq,hao2022efficient,yao2026vtrq,mao2026evt2}. All of them plan after a query has arrived; none decides what to promote before one does.

\noindent\textbf{Authenticated indexes.} Merkle hash trees give compact membership proofs~\cite{merkle1988digital}, and later schemes push proof generation to graph and semantic keyword predicates~\cite{yao2025vgq,yao2023learned}. \textsc{TS-HotIndex} is complementary to this line: it stores proof references inside the predictive index, so that an accelerated lookup remains as auditable as an ordinary one.

\noindent\textbf{Blockchain storage and data sharing.} Erasure coding and partitioning cut replication cost~\cite{qi2020bftstore,du2023partitionchain,zhang2025dynamicec}, sharding distributes transactions and states across committees~\cite{zamani2018rapidchain,liu2022shardingreview}, provenance systems model trustworthy lineage~\cite{yao2023efficient,moreau2013prov}, and distributed graph learning shows that transmitting only what has changed preserves exact computation~\cite{song2023adgnn}. None builds a temporal index over the next hot verifiable shards.

\noindent\textbf{Learned indexes and time-series modeling.} Learned indexes fit the data distribution to accelerate search~\cite{kraska2018case,ferragina2020pgm,galakatos2019fiting,ding2020alex,wu2021lipp}. Classical and neural forecasters capture trend, seasonality, and dependence~\cite{box2015time,chatfield1978holtwinters,taylor2018forecasting,hochreiter1997lstm}, lightweight sequential representations serve recurring decisions under a tight budget~\cite{yao2024tsec}, and work on moving and streaming data keeps a compact structure queryable and stable under continuous input~\cite{hu2024trajectorysurvey,li2020uncertaintrajectory,li2021trace,li2022evolutionary}. \textsc{TS-HotIndex} borrows from both, but predicts where a verifiable shard is reachable from, not what value a key holds.

\section{Problem Formulation}\label{sec:problem}

\subsection{System Model}
We consider a blockchain database consisting of an append-only block sequence $\mathcal{B}=\{B_1,B_2,\ldots,B_h\}$. Each block contains transactions, states, or application records. To reduce storage pressure, the ledger may be partitioned into shards or encoded fragments, and $\mathcal{S}=\{s_1,s_2,\ldots,s_n\}$ denotes the resulting set of retrievable shards.

{Verifiable retrieval requires knowing where a shard is stored and how it is certified. Two descriptors record these, and Section~\ref{sec:structure} combines them into one index entry.}

\begin{myDef}\label{def:location}
The \textbf{location descriptor} of a shard $s_i$, stored by one or more storage nodes, is
\begin{equation}
L_i=\langle node_i, pos_i, range_i, enc_i\rangle,
\end{equation}
where $node_i$ is the storage node, $pos_i$ is the physical offset or logical slot, $range_i$ is the covered block or transaction range, and $enc_i$ records optional encoding parameters.
\end{myDef}

\begin{myDef}\label{def:verification}
The \textbf{verification descriptor} of a shard $s_i$ is
\begin{equation}
V_i=\langle root_i, proof_i, ver_i\rangle,
\end{equation}
where $root_i$ is a committed digest, $proof_i$ a proof pointer or template, and $ver_i$ the version of the index commitment.
\end{myDef}

A query $q$ asks for a target record set $R(q)$ and expects both the results and the verification objects that certify them. The two descriptors are therefore what a query engine must hold before it can either fetch or accept an answer.

\subsection{Temporal Access Model}
Time is divided into equal windows $\{1,2,\ldots,t\}$.

\begin{myDef}\label{def:access}
The \textbf{access sequence} of shard $s_i$ at window $t$ is the bounded sequence
\begin{equation}
X_i^t=\{x_i^{t-L+1},x_i^{t-L+2},\ldots,x_i^t\},
\end{equation}
where $L$ is the sliding-window length and each element is the compact feature vector
\begin{equation}
x_i^t=\langle a_i^t,\rho_i^t,\Delta_i^t,\epsilon_i^t\rangle.
\end{equation}
Here $a_i^t$ is the number of accesses to $s_i$ in window $t$, $\rho_i^t$ is the read ratio, $\Delta_i^t$ is the average inter-arrival time, and $\epsilon_i^t$ is the failed verification ratio.
\end{myDef}

Every one of these signals is already produced by an ordinary deployment. They are read off the query log and the verification records, so maintaining $X_i^t$ adds no instrumentation to the retrieval path.

\begin{myEx}\label{ex:access}
Suppose window $t$ observes $a_1^t=120$ accesses on $s_1$ and $a_2^t=118$ on $s_2$, while window $t-1$ observed $40$ and $126$. A frequency counter ranks the two shards together, since they differ by less than $2\%$ in the current window. Yet $s_1$ has tripled and $s_2$ has declined, so only one of them is a candidate for the window to come.
\end{myEx}

\subsection{Problem Definition}
Given the shard set $\mathcal{S}$, the location descriptors $\mathcal{L}$, the verification descriptors $\mathcal{V}$, and the historical access sequences $\mathcal{X}$, the goal is to construct an index $\mathcal{I}$ that minimizes the expected cost of the next window's queries while preserving the verifiability of every result, that is,
\begin{equation}
\min_{\mathcal{I}} \sum_{q\in Q^{t+1}} P(q|\mathcal{X})\cdot C(q,\mathcal{I}),
\end{equation}
subject to
\begin{equation}
\textsc{Verify}(R(q),\Pi(q),root)=1,
\end{equation}
where $Q^{t+1}$ is the next-window query workload, $C(q,\mathcal{I})$ aggregates lookup, communication, reconstruction, and verification cost, and $\Pi(q)$ is the proof returned with the query result. The objective is an expectation over a predicted workload, whereas the constraint is not. It holds for every query, whatever the prediction says.

\section{The TS-HotIndex Framework}\label{sec:framework}

\subsection{Overview}

\begin{figure*}[t]
    \centering
    \includegraphics[width=0.7\textwidth, keepaspectratio]{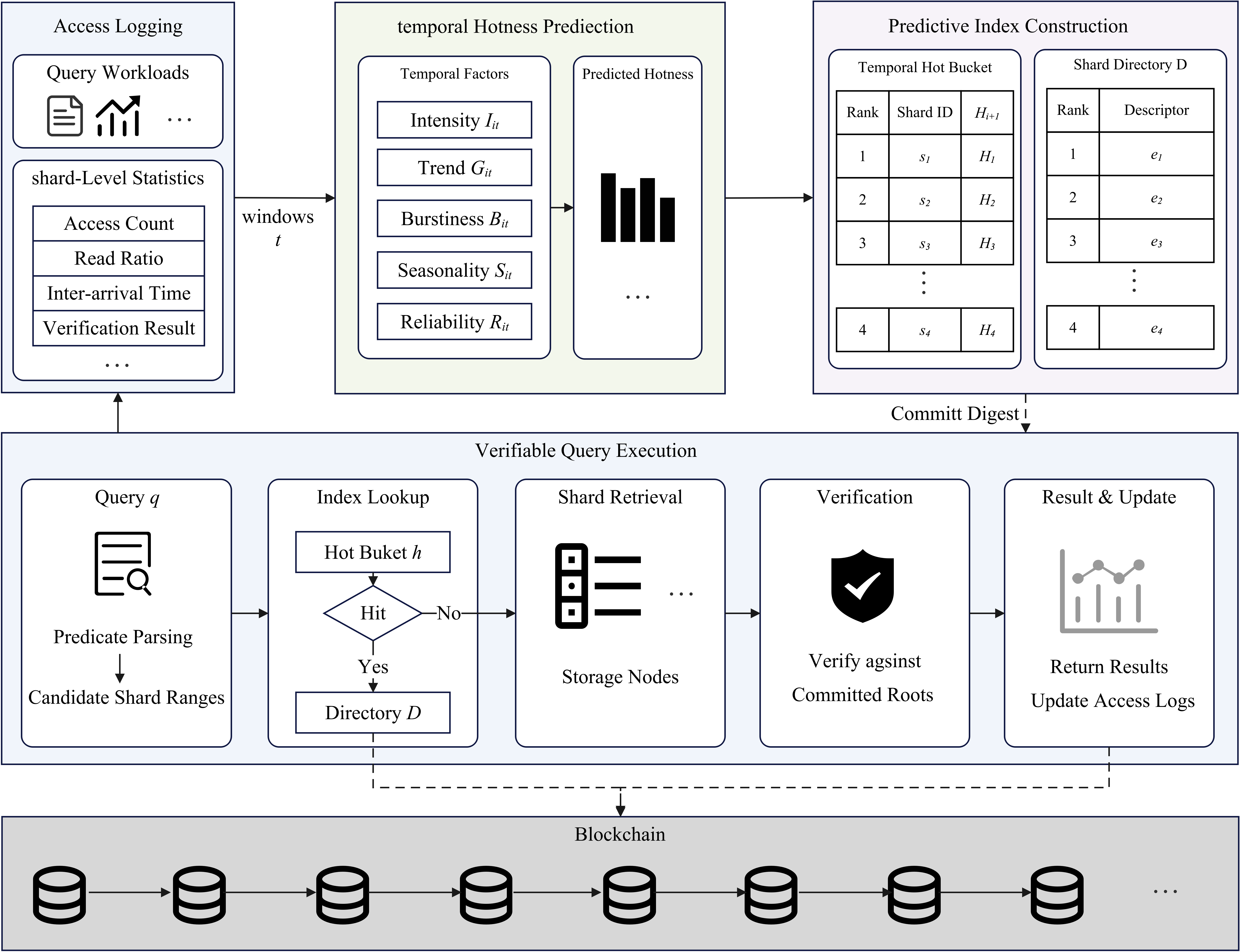}
    \caption{Overall architecture of TS-HotIndex.}
    \vspace{-5mm}
    \label{fig:ts_hotindex_framework}
\end{figure*}

\textsc{TS-HotIndex} supports proactive, efficient, and verifiable query localization over blockchain data whose access pattern evolves in time. Fig.~\ref{fig:ts_hotindex_framework} shows the architecture. It involves four components as follows.

\noindent\textbf{Access logging.} The logging component maintains shard-level workload statistics, that is, the sequences $X_i^t$ of Definition~\ref{def:access}. It records which shard a query touched and whether its verification succeeded, never the content of a query payload.

\noindent\textbf{Temporal hotness prediction.} The predictor turns those statistics into five interpretable factors per shard and estimates how likely each is to be a hotspot in the next window.

\noindent\textbf{Predictive index construction.} The construction component materializes the prediction, organizing the top-ranked shards into a temporal hot bucket while keeping a complete shard directory for global coverage.

\noindent\textbf{Verifiable query execution.} The execution component probes the hot bucket for fast candidate localization, consults the shard directory when the predicted set does not contain the required shards, and validates whatever is retrieved against the corresponding proof objects.

\textsc{TS-HotIndex} operates as a closed loop in five steps. First, the query workload of the current window is summarized into shard-level access statistics. Second, those statistics are transformed into temporal features and used to estimate each shard's hotness for the next window. Third, the predicted hot shards are materialized into a compact temporal hot bucket and linked to the shard directory holding storage and verification metadata. Fourth, an arriving query probes the hot bucket, falls back to the directory when necessary, retrieves the selected shards from the storage layer, and collects the verification objects that certify them. Fifth, the observed access and verification outcomes return to the logging component and become the prediction state of the following window. {In Fig.~\ref{fig:ts_hotindex_framework}, the top row covers steps one to three from left to right, with prediction and construction detailed in Sections~\ref{sec:prediction}--\ref{sec:construction}; the \emph{Verifiable Query Execution} row is step four (Section~\ref{sec:execution}); and the arrow from it back to \emph{Access Logging} is step five.}

Three principles govern the design. First, temporal prediction may introduce only limited computational overhead, so that the index can be refreshed periodically in an online environment. Second, an index entry must carry enough storage and verification metadata that acceleration never costs auditability. Third, prediction is a performance optimization rather than a correctness dependency, which is why a complete directory-based fallback path is retained.

\noindent\textbf{Threat model.} {\emph{Entities:} clients issue queries and verify results, the query engine maintains the index, storage nodes hold shards, and the blockchain layer holds committed digests. \emph{Trusted:} the blockchain layer and its digests. \emph{Adversaries:} a storage node may return} incomplete, stale, or tampered shard data. The predictive index itself is trusted for nothing beyond routing, since a client accepts a result only when its verification object is consistent with the committed root. The predictor is likewise untrusted in the sense that matters here. It may promote an irrelevant shard or miss a future hotspot, and neither outcome can make a wrong answer acceptable. {\emph{Objectives:} every accepted result is sound and complete.}

\subsection{Temporal Hotness Prediction}\label{sec:prediction}

For a shard $s_i$ at window $t$, \textsc{TS-HotIndex} considers five normalized factors: access intensity, growth trend, burstiness, seasonal recurrence, and verification reliability. {Intensity is the retrospective counter itself and serves stable popularity. Trend, burstiness, and seasonality each cover one of the three cases that counter misses (Section~\ref{sec:intro}): a rising shard against a decaying one of equal frequency, a surge over the shard's own baseline, and a shard hot only once per period. Reliability discounts a shard whose hits fail verification.}

The access intensity factor measures the relative activity of a shard within the current window:
\begin{equation}
I_i^t =
\frac{a_i^t}
{\max_j a_j^t+\eta},
\end{equation}
where $\eta$ is a small constant that avoids division by zero. The growth trend factor captures the recent rise in intensity:
\begin{equation}
G_i^t =
\frac{\max(0,a_i^t-a_i^{t-1})}
{\max_j |a_j^t-a_j^{t-1}|+\eta}.
\end{equation}
Admitting only positive changes emphasizes rising demand, which is what separates the two shards of Example~\ref{ex:access}.

The burstiness factor compares the current intensity against its recent average:
\begin{equation}
b_i^t =
\frac{a_i^t}
{\frac{1}{w}\sum_{\tau=t-w}^{t-1}a_i^\tau+\eta},
\qquad
B_i^t = \frac{b_i^t}{\max_j b_j^t+\eta},
\end{equation}
where $w$ is the short-term window length and $b_i^t$ is the raw burst ratio. Since $b_i^t$ is unbounded for a shard that was idle over the preceding $w$ windows, it is normalized against $\max_j b_j^t$, which puts $B_i^t$ on the $[0,1]$ scale of the other factors.

Longer-term recurrence is captured by the seasonal factor:
\begin{equation}
S_i^t =
\frac{1}{m}\sum_{r=1}^{m}
\exp\left(-\frac{\left|a_i^{t-rp}-a_i^t\right|}{\max_j a_j^t+\eta}\right),
\end{equation}
where $p$ is the assumed recurrence period and $m$ is the number of past cycles inspected, subject to $mp<L$ so that every window the sum reads is held by the access sequence of Definition~\ref{def:access}. The difference is divided by the current peak intensity because an exponential of the raw count difference would saturate to zero. The factor scores a shard highly when its current intensity resembles that at the corresponding periodic positions, which a frequency counter averages away.

The reliability factor uses recent verification behavior:
\begin{equation}
R_i^t = 1-\epsilon_i^t,
\end{equation}
where $\epsilon_i^t$ is the recent verification failure rate of $s_i$. Promoting a shard whose responses often fail verification buys no acceleration, since the query falls back to the directory anyway.

The predicted hotness of $s_i$ for the next window is then
\begin{equation}
\hat{H}_i^{t+1}
=
\alpha I_i^t
+
\beta G_i^t
+
\gamma B_i^t
+
\delta S_i^t
+
\mu R_i^t,
\end{equation}
where $\alpha+\beta+\gamma+\delta+\mu=1$. Since the five factors share a $[0,1]$ scale, $\hat{H}_i^{t+1}$ is a convex combination and stays in $[0,1]$. It is a promotion priority rather than an estimate of $P(q|\mathcal{X})$ alone: the first four factors estimate how likely $s_i$ is to be queried in the next window, and the fifth scales that estimate by how much a hit is expected to save, which ties the bucket to the objective of Section~\ref{sec:problem}.

A stable workload justifies weighting current intensity and recent trend, whereas a burst-oriented workload justifies a larger $\gamma$; the coefficients can be fitted on validation traces or adapted online. The weighted form is the simplest one that separates the three cases of Section~\ref{sec:intro}, and it keeps a refresh affordable on a node that is also serving queries.

\subsection{Predictive Query Index Structure}\label{sec:structure}

The predicted hotness scores form a two-level structure:
\begin{equation}
\mathcal{I}^{t+1}
=
\left\langle
\mathcal{H}^{t+1},
\mathcal{D}
\right\rangle.
\end{equation}

The temporal hot bucket $\mathcal{H}^{t+1}$ holds the top-$K$ shards by predicted hotness for the next window, whereas the shard directory $\mathcal{D}$ holds complete descriptors for every shard.

{Both levels reuse the descriptors of Section~\ref{sec:problem}: the directory stores $\langle L_i,V_i\rangle$ per shard, and an entry of the hot bucket adds the predicted hotness and an expiration time.}
Each shard is represented by an index entry
\begin{equation}
e_i =
\left\langle
sid_i,\;
\hat{H}_i^{t+1},\;
L_i,\;
V_i,\;
ttl_i
\right\rangle,
\end{equation}
where $sid_i$ is the shard identifier, $\hat{H}_i^{t+1}$ is its predicted hotness, and $L_i$ and $V_i$ are the descriptors of Definitions~\ref{def:location} and~\ref{def:verification}, carried in full so that a probe of the bucket never has to consult the directory for metadata; $range_i$ also supports predicate-based pruning. Finally, $ttl_i$ bounds the validity of the entry so that an expired prediction cannot stay active indefinitely. One entry therefore answers, in a single probe, all four questions Challenge~2 raised: where the shard is, how it is encoded, which proof certifies it, and whether the answer is still current.

The hot bucket is maintained as a bounded min-heap, or equivalently as a sorted array of $K$ entries under the admission rule of Section~\ref{sec:construction}, and the directory as a hash structure indexed by shard identifier and range key. Because the directory need not be rebuilt every window, maintenance is confined to the hot bucket and to the directory entries whose descriptors actually changed.

\subsection{Index Construction}\label{sec:construction}

Given the shard set, the historical access sequences, and the location and verification descriptors, construction derives the five temporal factors for each shard and computes the predicted hotness. The location and verification metadata are maintained in the complete directory, while only the top-$K$ entries, each with $ttl_i$ set to the end of window $t+1$, are retained in the hot bucket. The bucket is a bounded min-heap keyed on $\hat{H}$: an entry is admitted while the bucket is below capacity, and thereafter only if it outranks the current minimum, which is evicted to make room. The bucket therefore never exceeds $K$ entries, and one pass over the shards suffices to leave exactly the top-$K$ in it. Finally, the framework commits a digest over the updated bucket and the modified directory entries, binding the predictive index state to a verifiable version.

\subsection{Verifiable Query Execution}\label{sec:execution}

When a query $q$ arrives, \textsc{TS-HotIndex} first turns its predicates into candidate shard identifiers or ranges. The engine then probes the temporal hot bucket $\mathcal{H}^{t+1}$ to see whether the candidates are among the predicted hotspots. On a hit, the storage location and the proof reference come straight out of the predictive index. On a miss, the engine falls back to the complete directory $\mathcal{D}$. That fallback is what separates prediction accuracy from query correctness: even when a future hotspot is absent from the bucket, the directory provides an alternative localization path, so a prediction error costs efficiency and never completeness or verification soundness.

After localization, the engine retrieves the shards from the recorded nodes and positions and collects whatever the query type requires: Merkle paths, accumulated proofs, graph proofs, or semantic proof objects. The results are verified against the committed roots, and the observed outcomes enter the access log as the prediction state for the next window.

\subsection{Cost Analysis}

Let $n$ be the number of shards, $K$ the hot-bucket size, $L$ the length of the access sequence, and $u$ the number of shard descriptors that changed since the last window. Feature extraction costs $O(nL)$ in a direct implementation and $O(n)$ with rolling statistics. Constructing the bucket with a bounded heap costs $O(n\log K)$. A complete directory refresh costs $O(n)$, whereas an incremental refresh costs $O(u)$, so no full rebuild is needed when only the workload distribution moves. Storage is $O(K)$ for the bucket on top of the $O(n)$ entries the directory holds anyway.

On the query path, a hot-bucket lookup costs $O(\log K)$ for a sorted structure or $O(1)$ for a hash-assisted bucket, and a directory lookup costs $O(1)$ with a hash map or $O(\log n)$ with a tree. Let $P_{hit}$ be the probability that a query is localized through the hot bucket. The expected lookup cost is then
\begin{equation}
E[C]
=
C_H
+
(1-P_{hit})C_D
+
C_V,
\end{equation}
where $C_H$ is the hot-bucket lookup cost, $C_D$ the directory lookup cost, and $C_V$ the cost of proof retrieval and verification. The bucket probe is charged unconditionally, because the execution path above consults the bucket before the directory: a miss pays $C_H$ and $C_D$ both, and only a hit avoids $C_D$. A higher hit probability lowers the expected localization cost, provided the prediction and maintenance overhead stays bounded; Section~\ref{sec:exp} measures both sides of that trade.

Crucially, $C_V$ is untouched. \textsc{TS-HotIndex} does not alter the cryptographic verification complexity of the underlying query scheme, so a proof of length $\ell$ still verifies in $O(\ell)$ plus the cost of the query-specific predicate. The prediction overhead is amortized over a whole window, and the per-query addition is one bucket probe and one version check.

\subsection{Security and Consistency}

Because the predictive index records references to verification objects instead of treating a storage-node response as authoritative, a result is accepted only when its verification object is consistent with the committed root.

To keep an expired prediction out of the active bucket, every entry carries a time-to-live $ttl_i$. Once an entry expires, the engine bypasses it and reads the complete directory, and the bucket is refreshed from the observations of the latest window.

A distinction matters here, because the bucket caches two different things. A \emph{hotness misprediction} is harmless by construction: the shard is simply absent from the bucket, and the directory answers instead. A \emph{stale entry} is a separate failure mode, since a shard may be migrated or re-encoded while its entry is still within $ttl_i$, in which case the cached $node_i$ and $pos_i$ no longer locate it. This is why $ver_i$ travels in the entry. The engine compares it against the current commitment version before it uses an entry, and a mismatch is treated exactly as a miss and sent to the directory. Staleness therefore costs the same fallback that a misprediction does and never a wrong answer, but the two are caught by different mechanisms, and only the second needs the version check.

Index consistency follows from committing a digest over the hot bucket and the modified directory entries, so tampering with an entry is caught by digest verification. Likewise, a storage node that returns an incorrect shard fails the corresponding Merkle proof or query-specific verification procedure.

{These mechanisms cover the threat model case by case. (i)~\emph{Tampered, incomplete, or stale shard data} from a storage node fails the proof against the committed root (soundness, completeness). (ii)~\emph{A stale entry} is exposed by $ver_i$, and an expired one by $ttl_i$; either is treated as a miss and sent to the directory. (iii)~\emph{A forged index entry} fails the committed index digest. (iv)~\emph{A misprediction}, or an access log manipulated to cause one, can only keep useful entries out of the bucket, which costs a directory lookup and never a wrong answer.}

The predictive component therefore never determines whether a result is valid; authenticity, integrity, and completeness remain enforced by the verification mechanism.

\section{Experiments}
\label{sec:exp}

\subsection{Experimental Settings}\label{sec:exp-settings}

\noindent\textbf{Implementation.} All experiments run on a workstation with an M2 Pro processor and 16\,GB of memory under MacOS 14; all methods share one Python 3.11 simulator and cost model.

\noindent\textbf{Datasets.} Two datasets are evaluated. \textit{Ethereum} is a schema-compatible sample of 30 transaction events, whose accesses are sparse and spread over the ledger. \textit{Twemcached} is a cache trace of 6,000 requests generated from a fixed seed, whose read-skewed accesses concentrate on a small set of objects.

\noindent\textbf{Workloads.} Beyond the two primary datasets, the index diagnostics run four workloads, each isolating one temporal property and converted into shard-level access events. \textit{YCSB-A-like} and \textit{YCSB-F-like} are standard key-value access patterns whose popularity order does not move, and serve as the stationary reference. \textit{Bursty-hotspot} keeps the order but injects rapid bursts that lift a shard's intensity above its recent baseline. \textit{Hotspot-migration} moves the hot region across shards over time, so that the popularity order itself changes.

\noindent\textbf{Baselines.} Six methods are compared, in two groups, and the grouping governs how the numbers should be read.

\noindent\textit{Static Query Index} keeps the two-level authenticated structure of Section~\ref{sec:framework} but orders its hot entries by a fixed popularity ranking, instead of refreshing them from predicted next-window hotness. It is the ablation of the temporal component alone, and therefore the primary baseline.

\noindent\textit{Full Replication} places a complete copy on every node, so nothing is localized remotely and nothing is reconstructed, at the price of substantially higher storage redundancy.

\noindent\textit{BFT-Store}, \textit{PartitionChain} and \textit{Dynamic-EC} are the partitioned and erasure-coded placements~\cite{qi2020bftstore,du2023partitionchain,zhang2025dynamicec}. They are what the storage literature offers in place of replication, and they set the price of reconstructing a fragmented shard.

Static Query Index therefore isolates \emph{prediction} while holding placement fixed, and the remaining four isolate \emph{placement} while holding prediction absent. All six return verification metadata, so every reported cost carries the trust-related component and not only the retrieval one.

\noindent\textbf{Metrics.} Six metrics are reported: query latency, query throughput, index maintenance time, hot-bucket hit ratio, proof size, and verification time. Latency covers the retrieval and the verification component. Throughput follows from the latency model and node parallelism. Maintenance measures the cost of refreshing the predictive or the static hot structure. The hit ratio is the fraction of requests routed through the hot bucket. Proof size and verification time quantify what verifiability costs.

{\noindent\textbf{Parameters.} Unless stated otherwise the system uses 1,024 shards, a hot-bucket fraction of $8\%$, and a 256-KB verification object, and the node count is swept over $4$, $8$, $12$, $16$, $20$, $40$, $60$, $80$, and $100$. Nine node counts across two datasets and six methods give 108 configurations in all, of which the 20-node column is reported in full.}

\subsection{Query Performance}
\begin{figure}[t]
\centering
\begin{subfigure}{0.49\linewidth}
  \includegraphics[width=\linewidth]{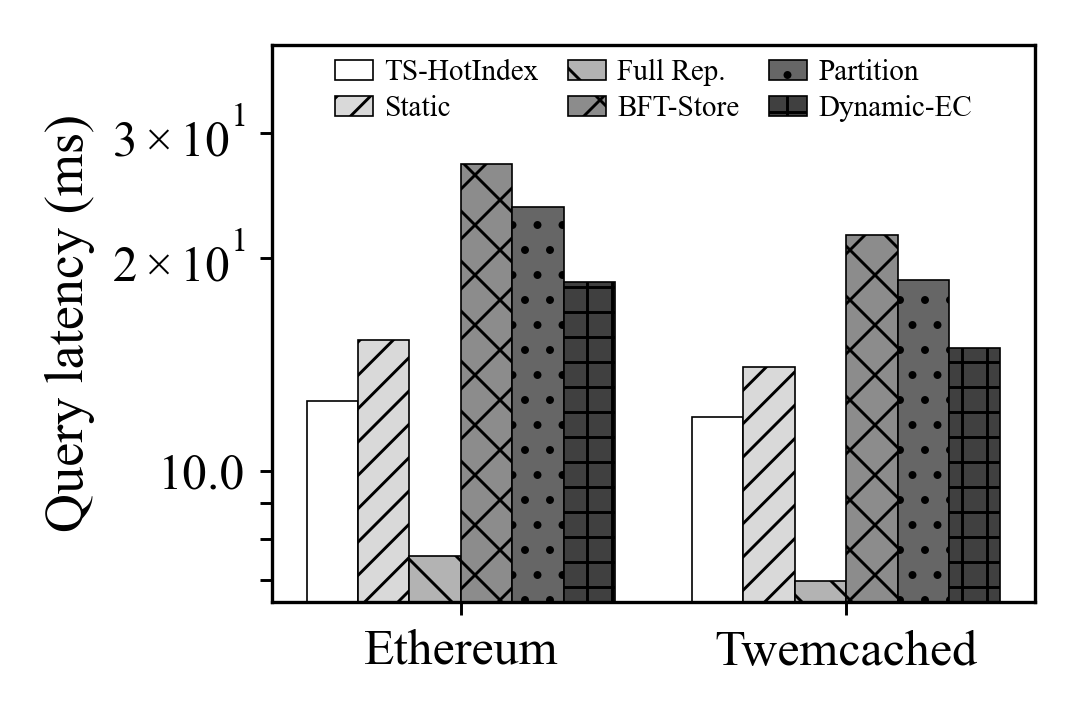}
  \caption{Query latency}
\end{subfigure}\hfill
\begin{subfigure}{0.49\linewidth}
  \includegraphics[width=\linewidth]{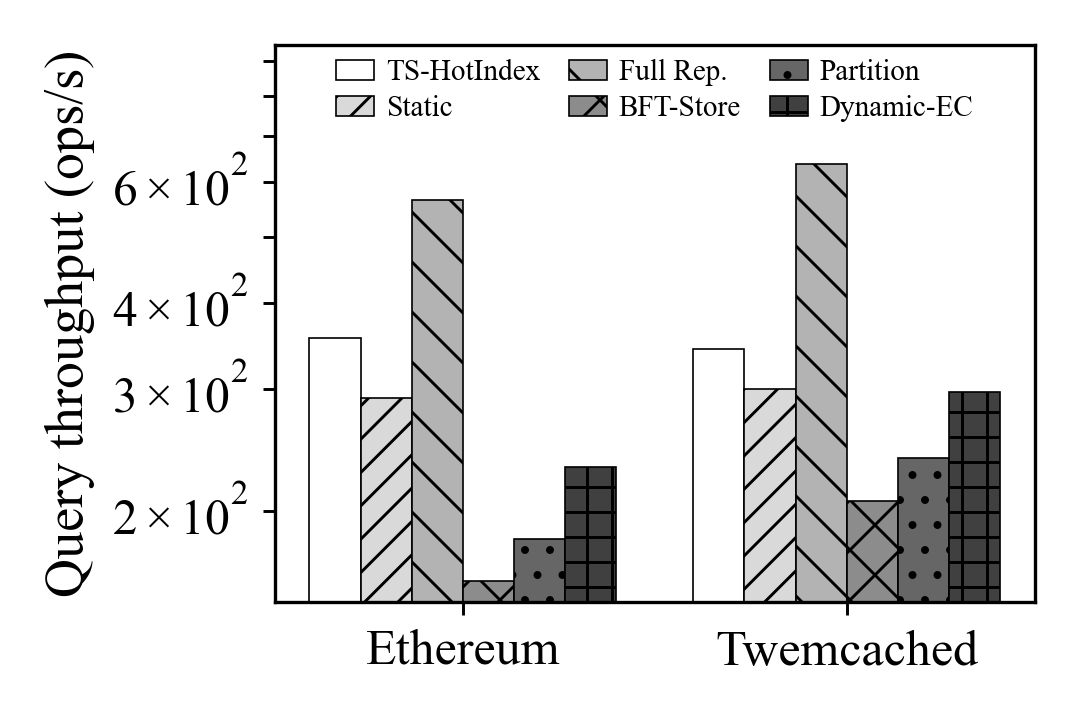}
  \caption{Query throughput}
\end{subfigure}
\caption{Cross-dataset comparison at 20 nodes.}
\vspace{-5mm}
\label{fig:cross}
\end{figure}

Fig.~\ref{fig:cross}(a) reports the cross-dataset latency comparison at 20 nodes. \textsc{TS-HotIndex} answers in 12.53\,ms on Ethereum and 11.91\,ms on Twemcached, against 15.33\,ms and 14.01\,ms for Static Query Index, a reduction of $18.2\%$ and $15.0\%$. This is because localization is the only stage the two methods do not share. They run the same proof path over the same placement and return the same class of verification object, so the temporal bucket earns its margin entirely by resolving a larger share of requests before the directory traversal. Among the coded baselines Dynamic-EC comes closest on Twemcached, at 14.93\,ms, and still ships a larger proof.

Moreover, we make one observation. Full Replication is the fastest method throughout, at 7.58\,ms and 6.98\,ms. This is a property of the comparison rather than a result. A complete copy on every node removes remote lookup and reconstruction from the cost model altogether, which is precisely the cost the coded and partitioned baselines exist to avoid, and it pays for that with substantially higher storage redundancy. It is included as the lower bound on localization latency, not as a candidate design for a large historical ledger.

\begin{figure}[t]
\centering
\begin{subfigure}{0.49\linewidth}
  \includegraphics[width=\linewidth]{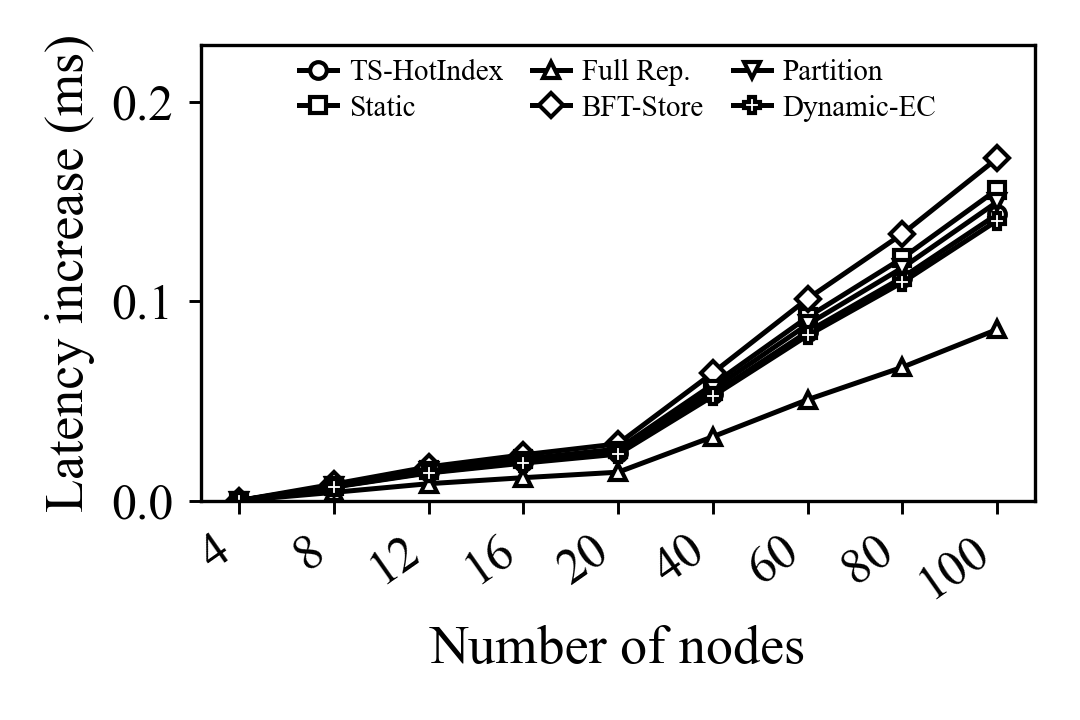}
  \caption{Ethereum}
\end{subfigure}\hfill
\begin{subfigure}{0.49\linewidth}
  \includegraphics[width=\linewidth]{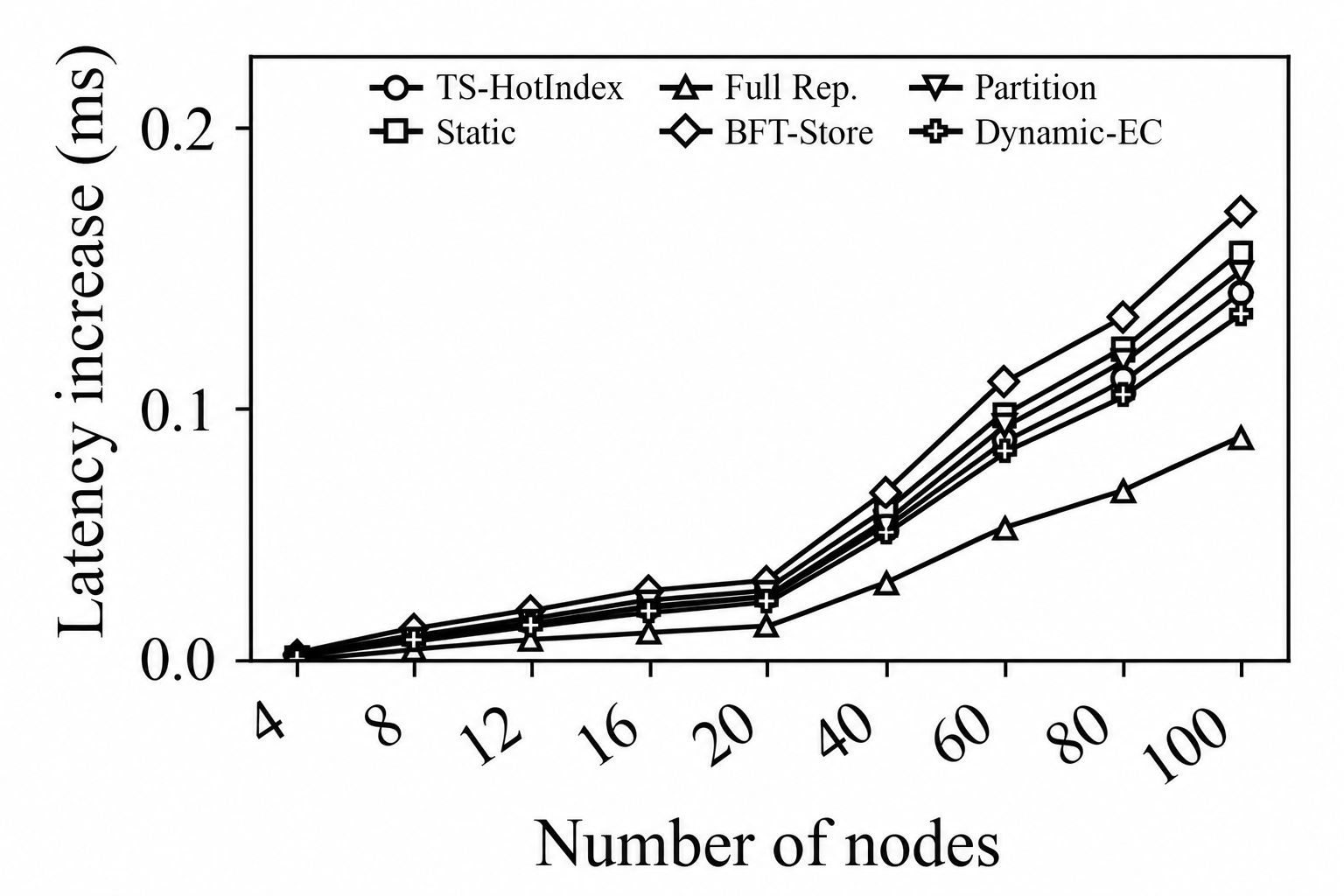}
  \caption{Twemcached}
\end{subfigure}
\caption{Latency increase over the 4-node baseline.}
\vspace{-4mm}
\label{fig:scal}
\end{figure}

Fig.~\ref{fig:scal} reports how latency drifts with the node count, plotted as the increase over the 4-node baseline so that a small drift stays legible. \textsc{TS-HotIndex} remains below Static Query Index at every evaluated node count on both primary datasets. This is because the predictor shrinks the expected directory and shard-localization term, which is the part of the model that grows with the number of participating nodes, whereas the proof verification that follows does not depend on where the shard was found. We make one observation. The separation is not expected on every workload. A perfectly stable popularity order is what a fixed index is built for, so the advantage of \textsc{TS-HotIndex} appears where the order changes, or where current intensity and recent trend disagree. The diagnostics below isolate exactly those two cases.

\begin{table}[t]
\centering
\scriptsize
\caption{Query performance at 20 nodes.}
\label{tab:query_results}
\begin{tabular}{lrrrr}
\toprule
Dataset/Method & Lat. (ms) & Th. (ops/s) & Proof (B) & Ver. (ms) \\
\midrule
Ethereum/TS-HotIndex & 12.535 & 356.777 & 412.16 & 0.033 \\
Ethereum/Static Index & 15.325 & 291.814 & 448.00 & 0.036 \\
Ethereum/Full Rep. & 7.581 & 565.543 & 215.04 & 0.020 \\
Ethereum/BFT-Store & 27.105 & 157.995 & 528.64 & 0.040 \\
Ethereum/PartitionChain & 23.579 & 181.617 & 483.84 & 0.035 \\
Ethereum/Dynamic-EC & 18.484 & 231.754 & 465.92 & 0.033 \\
\midrule
Twemcached/TS-HotIndex & 11.909 & 342.911 & 412.16 & 0.033 \\
Twemcached/Static Index & 14.011 & 300.105 & 448.00 & 0.036 \\
Twemcached/Full Rep. & 6.984 & 636.900 & 215.04 & 0.020 \\
Twemcached/BFT-Store & 21.524 & 206.462 & 528.64 & 0.040 \\
Twemcached/PartitionChain & 18.624 & 238.614 & 483.84 & 0.035 \\
Twemcached/Dynamic-EC & 14.928 & 297.773 & 465.92 & 0.033 \\
\bottomrule
\end{tabular}
\vspace{-5mm}
\end{table}

Table~\ref{tab:query_results} lists the 20-node results in full. On Ethereum, \textsc{TS-HotIndex} raises throughput by about $22.3\%$ over Static Query Index; on Twemcached, by about $14.3\%$. This is because throughput is derived from the same latency model under node parallelism, so the two metrics move together and the wider Ethereum throughput margin follows the wider Ethereum latency margin. The proof and verification columns barely separate the two methods (Section~\ref{sec:exp-verify}).

\subsection{Throughput and Index Diagnostics}
Fig.~\ref{fig:cross}(b) reports throughput on the same two datasets. \textsc{TS-HotIndex} exceeds Static Query Index and stays below Full Replication on both, consistent with the latency results. This is because the index changes how a shard is found and not how many copies of it exist, so it recovers part of the gap to replication without paying replication's storage. The predictive index therefore occupies a middle point between an aggressive full copy and a static authenticated directory.

\begin{figure}[t]
\centering
\begin{subfigure}{0.49\linewidth}
  \includegraphics[width=\linewidth]{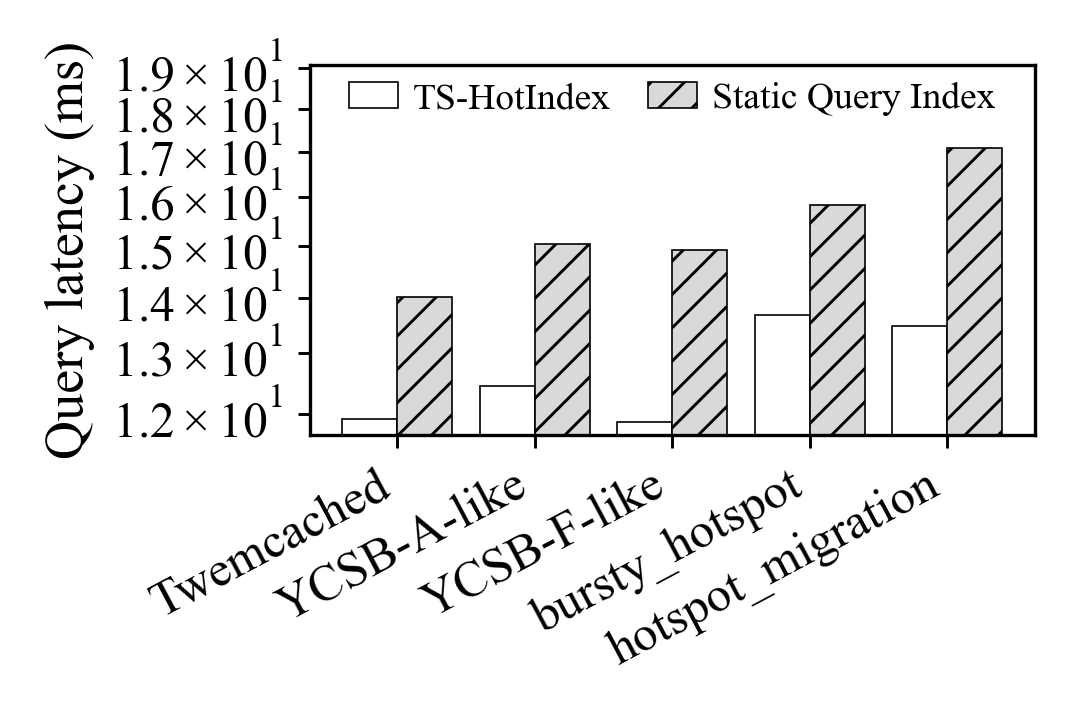}
  \caption{Query latency}
\end{subfigure}\hfill
\begin{subfigure}{0.49\linewidth}
  \includegraphics[width=\linewidth]{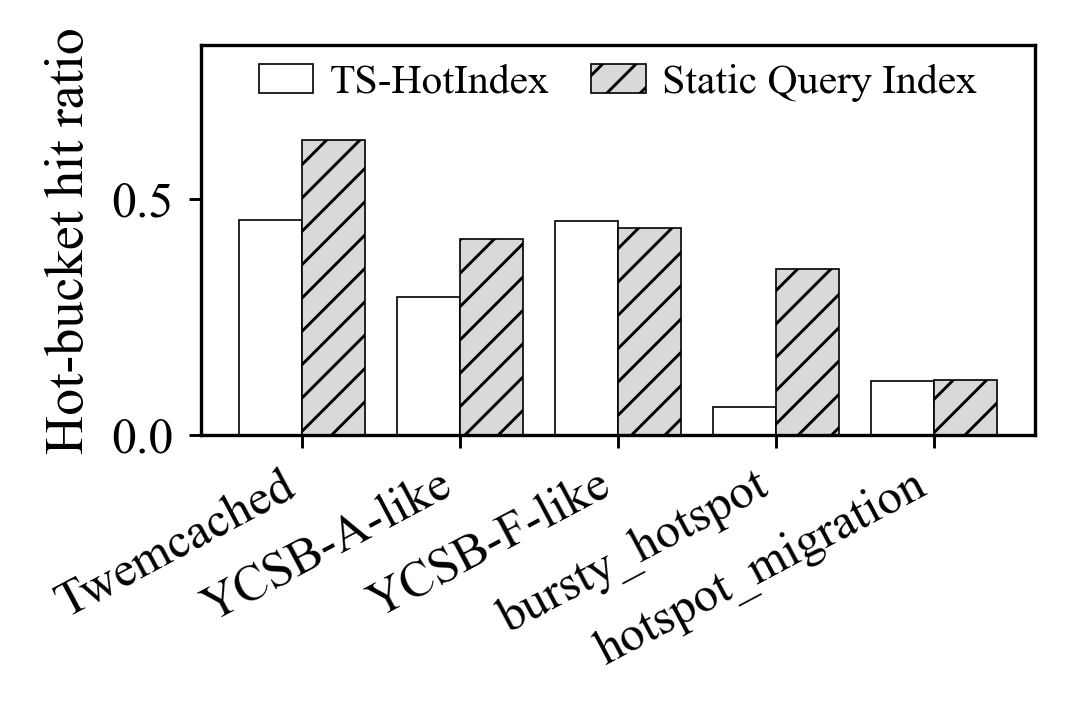}
  \caption{Hot-bucket hit ratio}
\end{subfigure}
\caption{Twemcached-related diagnostic workloads.}
\vspace{-4mm}
\label{fig:workloads}
\end{figure}

Fig.~\ref{fig:workloads} reports the workload-level behavior. On hotspot-migration, \textsc{TS-HotIndex} lowers latency from 17.09\,ms to 13.49\,ms, a reduction of about $21.1\%$. This is because the hot region moves faster than a fixed popularity order can follow, so the static bucket spends the window holding entries the workload has already left, whereas the growth-trend and burstiness factors re-rank the bucket from the window that just ended. On the YCSB-F-like workload the temporal index also holds the slightly higher hit ratio.

Moreover, we make one observation. On the Twemcached primary trace the static index holds the \emph{higher} hit ratio, $0.626$ against $0.457$, and is nevertheless the slower of the two, at 14.01\,ms against 11.91\,ms. This is because a hit ratio counts how often the bucket is consulted successfully, not what a successful consultation saves. Twemcached's popularity order is stable, so a fixed ordering keeps more of the trace resident in its bucket; the entries \textsc{TS-HotIndex} promotes instead carry a lower retrieval factor in the cost model, so each of its hits saves more than a hit on the static bucket does. The two quantities therefore have to be read together. A hit ratio reported on its own would have selected the slower index here. {The benefit thus depends on how stable the popularity order is: it tends to be larger where the order moves, as under hotspot-migration ($21.1\%$), than where it stays put, as on Twemcached ($15.0\%$).}

\textsc{TS-HotIndex} costs more to maintain than the static index, 15.35\,ms against 9.98\,ms at 20 nodes on the generated Twemcached workload. This is because recomputing the temporal factors and re-ranking the bucket is work a fixed ordering never performs. The overhead is bounded by the hot-bucket refresh rather than by the directory, and it is paid once per window against the queries of that entire window. Whether the trade pays is therefore a property of the workload, and the diagnostics say where it does. On hotspot-migration the same refresh buys the $21.1\%$ latency reduction above; on a stationary trace it buys considerably less.

\subsection{Verification Cost}\label{sec:exp-verify}

Table~\ref{tab:verification_cost} summarizes the verification cost at 20 nodes for both datasets. \textsc{TS-HotIndex} ships a 412.16-byte proof against 448 bytes for Static Query Index and verifies in 0.033\,ms against 0.036\,ms, differences of $8.0\%$ and $8.3\%$, respectively. These small differences arise because the predictive layer changes only which entry is consulted first. The proof is assembled by the same mechanism against the same commitment, so the remaining variation reflects the routed shard and its associated metadata rather than a different verification procedure. Each method reports the same values on Twemcached as on Ethereum, which supports the expected interpretation: hot-bucket prediction changes routing priority but adds no verification overhead of its own.

\begin{table}[t]
\centering
\scriptsize
\caption{Verification cost at 20 nodes.}
\label{tab:verification_cost}
\begin{tabular}{llrr}
\toprule
Dataset & Method & Proof size (B) & Verification time (ms) \\
\midrule
Ethereum & \textsc{TS-HotIndex} & 412.16 & 0.033 \\
Ethereum & Static Query Index & 448.00 & 0.036 \\
Twemcached & \textsc{TS-HotIndex} & 412.16 & 0.033 \\
Twemcached & Static Query Index & 448.00 & 0.036 \\
\bottomrule
\end{tabular}
\vspace{-5mm}
\end{table}

\section{Conclusion}\label{sec:conclusion}
In this paper, we propose \textsc{TS-HotIndex}, a time-series-aware predictive query indexing framework for blockchain data retrieval. It reads shard accesses off the query log, predicts next-window hotness from five interpretable factors, and materializes that prediction as a two-level index binding each predicted hot shard to its storage location and its proof reference. A complete shard directory absorbs whatever the predictor misses, so a prediction error costs a lookup and never a wrong answer. An experimental study offers evidence that \textsc{TS-HotIndex} outperforms a static authenticated index on the Ethereum workload and under hotspot migration, with proof size and verification time within $8.3\%$ of that index. In future research, it is of interest to learn the factor weights online and calibrate the predictor on real multi-chain traces.

\section*{Acknowledgment}
This work was supported by the Funds for Local Scientific and Technological Development under the Guidance of the Central Government under Grant 2026JH6/100400020, the National Natural Science Foundation of China under Grants 62432003 and 92567205, and the Fundamental Research Funds for the Central Universities under Grant N25BJD013.

\bibliographystyle{IEEEtran}
\bibliography{tshotindex}

@IEEEtranBSTCTL{IEEEexample:BSTcontrol,
  CTLuse_forced_etal       = "yes",
  CTLmax_names_forced_etal = "10",
  CTLnames_show_etal       = "10"
}

@inproceedings{androulaki2018hyperledger,
  author = {Elli Androulaki and Artem Barger and Vita Bortnikov and Christian Cachin and Konstantinos Christidis and Angelo De Caro and David Enyeart and Christopher Ferris and Gennady Laventman and Yacov Manevich and Srinivasan Muralidharan and Chet Murthy and Binh Nguyen and Manish Sethi and Gari Singh and Keith Smith and Alessandro Sorniotti and Chrysoula Stathakopoulou and Marko Vukoli{\'c} and Sharon Weed Cocco and Jason Yellick},
  title = {{Hyperledger Fabric}: A Distributed Operating System for Permissioned Blockchains},
  booktitle = {EuroSys},
  pages = {30:1--30:15},
  year = {2018},
  doi = {10.1145/3190508.3190538}
}

@inproceedings{dinh2017blockbench,
  author = {Tien Tuan Anh Dinh and Ji Wang and Gang Chen and Rui Liu and Beng Chin Ooi and Kian-Lee Tan},
  title = {{BLOCKBENCH}: A Framework for Analyzing Private Blockchains},
  booktitle = {SIGMOD},
  pages = {1085--1100},
  year = {2017},
  doi = {10.1145/3035918.3064033}
}

@article{el2019blockchaindb,
  author = {Muhammad El-Hindi and Carsten Binnig and Arvind Arasu and Donald Kossmann and Ravi Ramamurthy},
  title = {{BlockchainDB}: A Shared Database on Blockchains},
  journal = {PVLDB},
  volume = {12},
  number = {11},
  pages = {1597--1609},
  year = {2019},
  doi = {10.14778/3342263.3342636}
}

@inproceedings{xu2019vchain,
  author = {Cheng Xu and Ce Zhang and Jianliang Xu},
  title = {{vChain}: Enabling Verifiable {Boolean} Range Queries over Blockchain Databases},
  booktitle = {SIGMOD},
  pages = {141--158},
  year = {2019},
  doi = {10.1145/3299869.3300083}
}

@inproceedings{wang2022vchainplus,
  author = {Haixin Wang and Cheng Xu and Ce Zhang and Jianliang Xu and Zhe Peng and Jian Pei},
  title = {{vChain+}: Optimizing Verifiable Blockchain {Boolean} Range Queries},
  booktitle = {ICDE},
  pages = {1927--1940},
  year = {2022},
  doi = {10.1109/ICDE53745.2022.00190}
}

@inproceedings{yao2025vgq,
  author = {Zhongming Yao and Tianyi Li and Junchang Xin and Yushuai Li and Chenxu Wang and Zhiqiong Wang and Divesh Srivastava and Christian S. Jensen},
  title = {{VGQ}: Enabling Verifiable Graph Queries on Blockchain Systems},
  booktitle = {ICDE},
  pages = {3602--3614},
  year = {2025},
  doi = {10.1109/ICDE65448.2025.00269}
}

@article{hao2022efficient,
  author = {Kun Hao and Junchang Xin and Zhiqiong Wang and Zhongming Yao and Guoren Wang},
  title = {On Efficient Top-k Transaction Path Query Processing in Blockchain Database},
  journal = {Data Knowl. Eng.},
  volume = {141},
  pages = {102079},
  year = {2022},
  doi = {10.1016/j.datak.2022.102079}
}

@article{yao2023learned,
  author = {Zhongming Yao and Junchang Xin and Kun Hao and Zhiqiong Wang and Wancheng Zhu},
  title = {Learned-Index-Based Semantic Keyword Query on Blockchain},
  journal = {Mathematics},
  volume = {11},
  number = {9},
  pages = {2055},
  year = {2023},
  doi = {10.3390/math11092055}
}

@inproceedings{li2017etherql,
  author = {Yang Li and Kai Zheng and Ying Yan and Qi Liu and Xiaofang Zhou},
  title = {{EtherQL}: A Query Layer for Blockchain System},
  booktitle = {DASFAA},
  pages = {556--567},
  year = {2017},
  doi = {10.1007/978-3-319-55699-4_34}
}

@inproceedings{kalodner2020blocksci,
  author = {Harry A. Kalodner and Malte M{\"o}ser and Kevin Lee and Steven Goldfeder and Martin Plattner and Alishah Chator and Arvind Narayanan},
  title = {{BlockSci}: Design and Applications of a Blockchain Analysis Platform},
  booktitle = {USENIX Security},
  pages = {2721--2738},
  year = {2020}
}

@misc{yao2026vtrq,
  author = {Zhongming Yao and Junchang Xin and Yumeng Song and Yusen Mao and Kristian Torp and Yuemin Ding and Divesh Srivastava and Yushuai Li and Christian S. Jensen and Tianyi Li},
  title = {{VTRQ}: Enabling Verifiable Trajectory Range Queries in Hybrid-Storage Blockchains},
  year = {2026},
  note = {arXiv:2608.21314}
}

@inproceedings{mao2026evt2,
  author = {Yusen Mao and Zhongming Yao and Junchang Xin and Chenchen Yan and Yumeng Song and Zhongzhong Jiang and Zhiqiong Wang},
  title = {{EVT$^2$}: Efficient and Verifiable Trajectory Top-k Queries in Hybrid-Storage Blockchains},
  booktitle = {APWeb-WAIM},
  pages = {216--232},
  year = {2026},
  doi = {10.1007/978-981-92-5699-0_14}
}

@inproceedings{merkle1988digital,
  author = {Ralph C. Merkle},
  title = {A Digital Signature Based on a Conventional Encryption Function},
  booktitle = {CRYPTO},
  pages = {369--378},
  publisher = {Springer},
  year = {1988},
  doi = {10.1007/3-540-48184-2_32}
}

@inproceedings{yao2023efficient,
  author = {Zhongming Yao and Zhiqiong Wang and Liang Wen and Kun Hao and Junming Xu},
  title = {Efficient Blockchain Data Trusty Provenance Based on the {W3C PROV} Model},
  booktitle = {ADMA},
  pages = {61--76},
  year = {2023},
  doi = {10.1007/978-3-031-46677-9_5}
}

@misc{moreau2013prov,
  author = {Luc Moreau and Paolo Missier},
  title = {{PROV-DM}: The {PROV} Data Model},
  year = {2013},
  note = {{W3C} Recommendation, 30 April 2013}
}

@inproceedings{qi2020bftstore,
  author = {Xiaodong Qi and Zhao Zhang and Cheqing Jin and Aoying Zhou},
  title = {{BFT-Store}: Storage Partition for Permissioned Blockchain via Erasure Coding},
  booktitle = {ICDE},
  pages = {1926--1929},
  year = {2020},
  doi = {10.1109/ICDE48307.2020.00205}
}

@article{du2023partitionchain,
  author = {Zhengyi Du and Xiongtao Pang and Haifeng Qian},
  title = {{PartitionChain}: A Scalable and Reliable Data Storage Strategy for Permissioned Blockchain},
  journal = {TKDE},
  volume = {35},
  number = {4},
  pages = {4124--4136},
  year = {2023},
  doi = {10.1109/TKDE.2021.3136556}
}

@article{zhang2025dynamicec,
  author = {Mizhipeng Zhang and Chentao Wu and Jie Li and Minyi Guo},
  title = {{Dynamic-EC}: An Efficient Dynamic Erasure Coding Method for Permissioned Blockchain Systems},
  journal = {FCS},
  volume = {19},
  number = {1},
  pages = {191101},
  year = {2025},
  doi = {10.1007/s11704-023-3209-3}
}

@inproceedings{zamani2018rapidchain,
  author = {Mahdi Zamani and Mahnush Movahedi and Mariana Raykova},
  title = {{RapidChain}: Scaling Blockchain via Full Sharding},
  booktitle = {CCS},
  pages = {931--948},
  year = {2018},
  doi = {10.1145/3243734.3243853}
}

@article{liu2022shardingreview,
  author = {Yizhong Liu and Jianwei Liu and Marcos Antonio Vaz Salles and Zongyang Zhang and Tong Li and Bin Hu and Fritz Henglein and Rongxing Lu},
  title = {Building Blocks of Sharding Blockchain Systems: Concepts, Approaches, and Open Problems},
  journal = {Comput. Sci. Rev.},
  volume = {46},
  pages = {100513},
  year = {2022},
  doi = {10.1016/j.cosrev.2022.100513}
}

@inproceedings{kraska2018case,
  author = {Tim Kraska and Alex Beutel and Ed H. Chi and Jeffrey Dean and Neoklis Polyzotis},
  title = {The Case for Learned Index Structures},
  booktitle = {SIGMOD},
  pages = {489--504},
  year = {2018},
  doi = {10.1145/3183713.3196909}
}

@article{ferragina2020pgm,
  author = {Paolo Ferragina and Giorgio Vinciguerra},
  title = {The {PGM}-index: A Fully-Dynamic Compressed Learned Index with Provable Worst-Case Bounds},
  journal = {PVLDB},
  volume = {13},
  number = {8},
  pages = {1162--1175},
  year = {2020},
  doi = {10.14778/3389133.3389135}
}

@inproceedings{galakatos2019fiting,
  author = {Alex Galakatos and Michael Markovitch and Carsten Binnig and Rodrigo Fonseca and Tim Kraska},
  title = {{FITing-Tree}: A Data-Aware Index Structure},
  booktitle = {SIGMOD},
  pages = {1189--1206},
  year = {2019},
  doi = {10.1145/3299869.3319860}
}

@inproceedings{ding2020alex,
  author = {Jialin Ding and Umar Farooq Minhas and Jia Yu and Chi Wang and Jaeyoung Do and Yinan Li and Hantian Zhang and Badrish Chandramouli and Johannes Gehrke and Donald Kossmann and David B. Lomet and Tim Kraska},
  title = {{ALEX}: An Updatable Adaptive Learned Index},
  booktitle = {SIGMOD},
  pages = {969--984},
  year = {2020},
  doi = {10.1145/3318464.3389711}
}

@article{wu2021lipp,
  author = {Jiacheng Wu and Yong Zhang and Shimin Chen and Yu Chen and Jin Wang and Chunxiao Xing},
  title = {Updatable Learned Index with Precise Positions},
  journal = {PVLDB},
  volume = {14},
  number = {8},
  pages = {1276--1288},
  year = {2021},
  doi = {10.14778/3457390.3457393}
}

@book{box2015time,
  author = {George E. P. Box and Gwilym M. Jenkins and Gregory C. Reinsel and Greta M. Ljung},
  title = {Time Series Analysis: Forecasting and Control},
  edition = {5},
  publisher = {Wiley},
  address = {Hoboken, NJ, USA},
  year = {2015}
}

@article{chatfield1978holtwinters,
  author = {Chris Chatfield},
  title = {The {Holt-Winters} Forecasting Procedure},
  journal = {J. R. Stat. Soc. Ser. C},
  volume = {27},
  number = {3},
  pages = {264--279},
  year = {1978},
  doi = {10.2307/2347162}
}

@article{taylor2018forecasting,
  author = {Sean J. Taylor and Benjamin Letham},
  title = {Forecasting at Scale},
  journal = {Am. Stat.},
  volume = {72},
  number = {1},
  pages = {37--45},
  year = {2018},
  doi = {10.1080/00031305.2017.1380080}
}

@article{hochreiter1997lstm,
  author = {Sepp Hochreiter and J{\"u}rgen Schmidhuber},
  title = {Long Short-Term Memory},
  journal = {Neural Comput.},
  volume = {9},
  number = {8},
  pages = {1735--1780},
  year = {1997},
  doi = {10.1162/neco.1997.9.8.1735}
}

@article{hu2024trajectorysurvey,
  author = {Danlei Hu and Lu Chen and Hanxi Fang and Ziquan Fang and Tianyi Li and Yunjun Gao},
  title = {Spatio-Temporal Trajectory Similarity Measures: A Comprehensive Survey and Quantitative Study},
  journal = {TKDE},
  volume = {36},
  number = {5},
  pages = {2191--2212},
  year = {2024},
  doi = {10.1109/TKDE.2023.3323535}
}

@article{li2020uncertaintrajectory,
  author = {Tianyi Li and Ruikai Huang and Lu Chen and Christian S. Jensen and Torben Bach Pedersen},
  title = {Compression of Uncertain Trajectories in Road Networks},
  journal = {PVLDB},
  volume = {13},
  number = {7},
  pages = {1050--1063},
  year = {2020},
  doi = {10.14778/3384345.3384353}
}

@article{li2021trace,
  author = {Tianyi Li and Lu Chen and Christian S. Jensen and Torben Bach Pedersen},
  title = {{TRACE}: Real-Time Compression of Streaming Trajectories in Road Networks},
  journal = {PVLDB},
  volume = {14},
  number = {7},
  pages = {1175--1187},
  year = {2021},
  doi = {10.14778/3450980.3450987}
}

@inproceedings{li2022evolutionary,
  author = {Tianyi Li and Lu Chen and Christian S. Jensen and Torben Bach Pedersen and Yunjun Gao and Jilin Hu},
  title = {Evolutionary Clustering of Moving Objects},
  booktitle = {ICDE},
  pages = {2399--2411},
  year = {2022},
  doi = {10.1109/ICDE53745.2022.00225}
}

@inproceedings{yao2024tsec,
  author = {Yuanyuan Yao and Hailiang Jie and Lu Chen and Tianyi Li and Yunjun Gao and Shiting Wen},
  title = {{TSec}: An Efficient and Effective Framework for Time Series Classification},
  booktitle = {ICDE},
  pages = {1394--1406},
  year = {2024},
  doi = {10.1109/ICDE60146.2024.00115}
}

@article{song2023adgnn,
  author = {Zhen Song and Yu Gu and Tianyi Li and Qing Sun and Yanfeng Zhang and Christian S. Jensen and Ge Yu},
  title = {{ADGNN}: Towards Scalable {GNN} Training with Aggregation-Difference Aware Sampling},
  journal = {SIGMOD},
  volume = {1},
  number = {4},
  pages = {229:1--229:26},
  year = {2023},
  doi = {10.1145/3626716}
}

@inproceedings{xu2026tcrl,
  author = {Wentao Xu and Zhongming Yao and Weihao Li and Zhenghang Song and Yumeng Song and Tianyi Li and Yushuai Li},
  title = {{TCRL}: Temporal-Coupled Adversarial Training for Robust Constrained Reinforcement Learning in Worst-Case Scenarios},
  booktitle = {AAMAS},
  pages = {3489--3491},
  year = {2026}
}

@misc{li2026localizing,
  author = {Bingjie Li and Yumeng Song and Zhongming Yao and Tianyi Li},
  title = {Localizing Emergent Failures in Agentic {AI}: Recovering Minimal Repair Families via Counterfactual Replay},
  year = {2026},
  note = {arXiv:2608.29228}
}

@article{liu2026clusteredfl,
  author = {Ziming Liu and Bonan Huang and Cheng Zhang and Zhongming Yao and Tianyi Li and Qiuye Sun and Yushuai Li},
  title = {Clustered Federated Learning for Energy-Harvesting Smart Meters in {P2P} Energy Trading},
  journal = {TGCN},
  volume = {10},
  number = {1},
  pages = {585--596},
  year = {2026},
  doi = {10.1109/TGCN.2025.3591768}
}

\end{document}